\documentclass[twocolumn]{aastex701}

\usepackage{nameref}
\usepackage{hyperref}
\usepackage{url}
\usepackage{float}
\usepackage{xcolor}

\shorttitle{Thorium in FGK Planet-Host Stars}
\shortauthors{Choudhary et al.}

\begin{document}

\title{Thorium Abundances in FGK Planet-Host Stars: Galactic Chemical Evolution and Constraints on a Planet-Host Signature}

\author[orcid=0009-0004-6657-2260,sname='Choudhary']{Anupma Choudhary}
\affiliation{Department of Mathematics and Computing, Indian Institute of Technology (Indian School of Mines), Dhanbad 826004, India}
\email[show]{22dr0020@iitism.ac.in}
\email{anupmachoudhary11@gmail.com}

\author[orcid=0009-0001-4813-0432,sname='Saraf']{Pallavi Saraf}
\altaffiliation{Both authors contributed equally to this work.}
\affiliation{Physical Research Laboratory, Ahmedabad 380059, India}
\affiliation{Indian Institute of Astrophysics, II Block, Koramangala, Bengaluru 560034, India}
\email{pallavi@prl.res.in}

\author[orcid=0000-0003-1371-8890,sname='Swastik']{C.\ Swastik}
\altaffiliation{Both authors contributed equally to this work.}
\affiliation{Dipartimento di Fisica ``Aldo Pontremoli'', Universit\`a degli Studi di Milano, Via Celoria 16, 20133 Milano, Italy}
\email{swastikiia@gmail.com}

\author[orcid=0000-0001-9569-2297,sname='Kushvah']{Badam Singh Kushvah}
\affiliation{Department of Mathematics and Computing, Indian Institute of Technology (Indian School of Mines), Dhanbad 826004, India}
\email{bskush@iitism.ac.in}

\author[orcid=0009-0008-3833-2496,sname='Dhirwan']{Naveen K.\ Dhirwan}
\affiliation{Department of Mathematics and Computing, Indian Institute of Technology (Indian School of Mines), Dhanbad 826004, India}
\email{23dr0090@iitism.ac.in}

\author[orcid=0000-0003-0799-969X,sname='Banyal']{Ravinder K.\ Banyal}
\affiliation{Indian Institute of Astrophysics, II Block, Koramangala, Bengaluru 560034, India}
\email{banyal@iiap.res.in}

\author[orcid=0000-0003-0891-8994,sname='Sivarani']{Thirupathi Sivarani}
\affiliation{Indian Institute of Astrophysics, II Block, Koramangala, Bengaluru 560034, India}
\email{sivarani@iiap.res.in}

\author[orcid=0009-0007-0745-9147,sname='Gopinathan']{Maheswar Gopinathan}
\affiliation{Indian Institute of Astrophysics, II Block, Koramangala, Bengaluru 560034, India}
\email{maheswarg@iiap.res.in}

\begin{abstract}
Thorium ($^{232}$Th) is a long-lived radioactive $r$-process element that traces Galactic chemical evolution and serves as an important source of radiogenic heat in rocky planets. We measure Th from the Th\,II 4019.129\,\AA\ line in 823 FGK dwarfs observed in the HARPS-GTO program, 154 of which host planets, and obtain reliable abundances for 624 of them, which we use to trace disk enrichment and to compare planet hosts with non-hosts. In these stars $[\mathrm{Th/Fe}]$ decreases with increasing $[\mathrm{Fe/H}]$ while $[\mathrm{Th/Mg}]$ stays flat, showing that Th has been enriched in the Galactic disk on the same timescale as the $\alpha$ elements produced by core collapse supernovae. At fixed $[\mathrm{Fe/H}]$ and $T_{\rm eff}$, planet hosts have $[\mathrm{Th/Fe}]$ lower than non-hosts by $0.031\pm0.014$\,dex, a deficit of about $7 \%$ in Th. This deficit is present in all four Th ratios, remains when stellar age is taken into account or only thin disk stars are used, and persists under every change to the line list. Hosts and non-hosts have the same $[\mathrm{Eu/Fe}]$, so the deficit is specific to Th rather than to the $r$-process as a whole, and it cannot come from locking rocky material into planets, which would produce a similar deficit in $[\mathrm{Mg/Fe}]$ that the hosts do not show. Finally, $[\mathrm{Th/Eu}]$ decreases with stellar age at $0.014\pm0.002$\,dex\,Gyr$^{-1}$, about two thirds of the rate expected from the decay of $^{232}$Th alone. Our results establish Th as a tracer of disk chemical evolution in FGK dwarfs and reveal a Th deficit specific to planet hosts.
\end{abstract}


\section{Introduction}\label{sec:Intro}

Since the discovery of the first exoplanet around a solar-type star \citep{1995Natur.378..355M}, more than 6000 exoplanets have been confirmed, and machine-learning methods are being developed to identify more in transit light curves \citep{choudhary2025exoplanet}. The known planets span a wide range of architectures that includes hot Jupiters orbiting well inside Mercury's orbit around the Sun \citep{Dawson_2018,hinkel2024hoststarscompositionsinfluence}. This diversity raises the question of how far the composition of the host star's natal cloud shapes the planets that form around it.

The two leading theories of planet formation are core accretion \citep{pollack1996formation,ida2004toward,mordasini2009extrasolar}, in which a $\sim$10--15\,$M_\oplus$ rocky core accretes a gaseous envelope, and gravitational instability \citep{boss1997giant,boss2002stellar}, in which a self-gravitating disk fragments into bound clumps. Evidence for the grain growth that starts core accretion is seen in protoplanetary disks such as LkCa 15 \citep{swastik2026lkca}, and protoplanet candidates are now being found around young stars, including EK Cha b \citep{alarcon2026ekcha}. The correlation between giant-planet occurrence and stellar metallicity \citep{1998A&A...334..221G,2001AJ....121..432G,santos2001metal,santos2003statistical,fischer2005planet,sousa2008spectroscopic,sousa2011spectroscopicb,2011A&A...535L..11A} supports core accretion, while giant planets around metal-poor stars \citep{cochran2007planetary,curto2010harps} show that the channel is not closed at low [Fe/H]. Hosts of directly imaged wide-orbit planets and brown dwarfs also have near-solar metallicities, with no strong metal-rich bias \citep{2021AJ....161..114S,swastik2026wispit,swastik2026browndwarf}. Neptune- and super-Earth hosts display [Fe/H] distributions close to those of non-host stars \citep{udry2006harps,sousa2008spectroscopic,ghezzi2010stellar,mayor2011harps,sousa2011spectroscopicb}.

Individual elemental abundance ratios carry information about stellar and planetary formation histories that cannot be captured by bulk metallicity alone \citep{gonzalez2009stars,2014prpl.conf..643H,swastik2022galactic,unni2022carbon,swastik2024chemical}. At fixed metallicity, planet hosts show mild enhancements in $\alpha$- and refractory elements such as Mg, Si, S, Ca, and Ti, which are key constituents of rocky planets \citep{brugamyer2011silicon,adibekyan2012overabundance,hinkel2014stellar,brewer2016spectral,brewer2018spectral,2021PSJ.....2..113S,unterborn2023nominal}, and they are reported to be over-abundant in Zn at $[\mathrm{Fe/H}]<-0.1$ \citep{delgadoe2017chemical,delgado2018chemical}. The neutron-capture elements produced by the slow ($s$-) and rapid ($r$-) processes \citep{burbidge1957synthesis,sneden2008neutron,cowan2021origin,saraf.etal.2025} show large star-to-star scatter at fixed [Fe/H] \citep{battistini2016origin,delgadog2019abundance}, particularly for $r$-process species whose progenitors are rare and stochastic \citep{rosswog2014long,kasen2017origin,siegel2019collapsars,2025A&A...694A.180M}. This scatter persists in nearby FGK stars \citep{hinkel2014stellar} and propagates into inferred exoplanet bulk compositions \citep{hinkel2024hoststarscompositionsinfluence}.

Among the actinides, thorium is of particular interest. Its dominant isotope $^{232}$Th has a half-life of $\sim$14.05\,Gyr \citep{2001Natur.409..691C}, comparable to the age of the Universe, and with $^{238}$U and $^{40}$K its decay supplies $\sim$30--50\% of Earth's internal heat \citep{2015ApJ...806..139U}, which drives mantle convection, plate tectonics, and long-term volatile cycling. This heat is one factor in planetary habitability, which also depends on the parent star and its stellar neighborhood \citep{pyne2025neighborhood}. Rocky planets inherit their Th from the protoplanetary disk, so the Th content of the host star sets the radiogenic heat budget available to its planets, and this budget varies among solar twins \citep{2015ApJ...806..139U}. As a pure $r$-process element, Th also traces rare-event nucleosynthesis in a star's birth environment, and because Eu is stable, $[\mathrm{Th/Eu}]$ serves as a radioactive clock \citep{cowan2021origin}. Th has been measured in metal-poor halo stars \citep{1987Natur.328..127B,saraf2023decoding,saraf.etal.2024}, in solar twins \citep{2015ApJ...806..139U,botelho2019thorium}, and in disk FGK dwarfs \citep{2005A&A...434..301D,2005A&A...440.1153D,mishenina2022enrichment}, but not in a large homogeneous sample containing both planet hosts and non-host stars.

Here we measure Th in 823 FGK dwarfs from the HARPS-GTO (High Accuracy Radial velocity Planet Searcher Guaranteed Time Observations) planet-search program \citep{2003Msngr.114...20M,curto2010harps,santos2011harps,mayor2011harps}, comprising 154 planet hosts and 669 stars without known planets. Because the Th\,II 4019.129\,\AA\ line is weak and blended, we calibrate the blending lines on the Sun and give every measurement an error budget tested with synthetic line injections. We address three questions: (i) How does Th evolve with metallicity in disk dwarfs relative to $\alpha$- and iron-peak elements? (ii) After controlling for the Galactic chemical evolution (GCE) relation and stellar parameters, do planet hosts differ in $[\mathrm{Th}/X]$ from non-host stars? (iii) Is the relationship between $[\mathrm{Th}/\mathrm{Eu}]$ and age consistent with the radioactive decay of $^{232}$Th?

The rest of the paper is organized as follows. Section~\ref{sec:Sample} describes the sample selection and the spectroscopic data. Section~\ref{sec:Data} details the abundance analysis and error budget. Section~\ref{sec:Result} presents the GCE behavior of Th (Section~\ref{subsec:GCE}), the host versus non-host comparison and its dependence on planet mass (Section~\ref{subsec:host_v_nonhost}), the controlled analysis (Section~\ref{subsec:control}), and the $[\mathrm{Th}/\mathrm{Eu}]$ diagnostic (Section~\ref{subsec:TheEu}). Section~\ref{sec:Discussion} discusses the interpretation, and Section~\ref{sec:Conclu} summarizes the conclusions.

\section{Sample and Spectroscopic Data}\label{sec:Sample}

The sample is drawn from the HARPS-GTO planet-search programs \citep{2003Msngr.114...20M,curto2010harps,santos2011harps,mayor2011harps}, observed with the HARPS spectrograph ($R\sim115{,}000$) at the ESO 3.6\,m telescope at La Silla. For all stars we adopt the homogeneous spectroscopic stellar parameters ($T_{\rm eff}$, $\log g$, $[\mathrm{Fe/H}]$, $v_{\rm mic}$) of \citet{sousa2008spectroscopic,sousa2011spectroscopicb}, together with the S/N and the abundances of the blending elements from the HARPS-GTO abundance catalogs (V, Cr, Mn, Co, and Ni from \citealt{adibekyan2012chemical}; Ce and Nd from \citealt{delgadoe2017chemical}; C from \citealt{suarezandres2017carbon}), and $v\sin i$ from \citet{costasilva2020sulfur}. Planet hosts are the stars with at least one planet in the NASA Exoplanet Archive \citep[planetary-systems composite table, accessed 2026 November 1;][]{2013PASP..125..989A}.
We attempt a Th fit for every FGK dwarf with $T_{\rm eff}<7500$\,K and $\log g\geq3.5$ whose spectrum allows the radial-velocity correction in the 4019\,\AA\ region to converge. The analysis uses the 624 stars with reliable Th abundances (Section~\ref{subsec:solar}).

The working sample of 823 stars spans $T_{\rm eff}\in[4650,6790]$\,K, $\log g\in[3.6,4.8]$, and $[\mathrm{Fe/H}]\in[-1.15,+0.55]$, and the planet hosts lie well within these limits. Planet masses ($M_p$) are the largest minimum mass ($M_p\sin i$) of each system in the Archive, or the true mass where no $M_p\sin i$ is listed.

\begin{figure}
    \centering
    \includegraphics[width=\columnwidth]{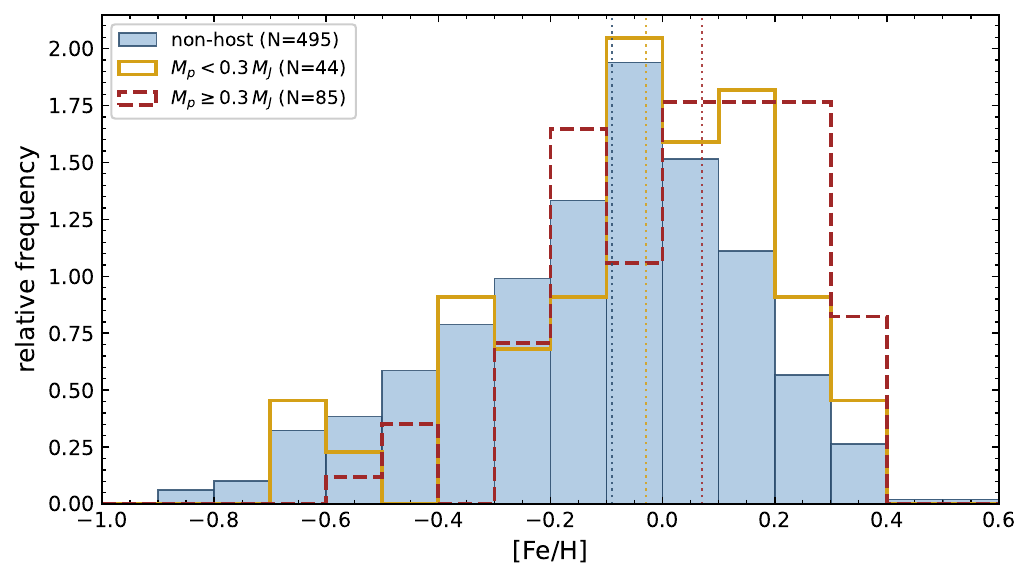}
    \caption{Relative-frequency histograms of $[\mathrm{Fe/H}]$ for non-host stars (blue filled), low-mass-planet hosts ($M_p<0.3\,M_J$; gold outline), and giant-planet hosts ($M_p\geq0.3\,M_J$; red dashed outline) in the quality-screened sample. Vertical dotted lines mark the medians. Giant-planet hosts are offset to higher $[\mathrm{Fe/H}]$ than non-hosts by $+0.16$\,dex at the median, and low-mass-planet hosts by $+0.06$\,dex.}
    \label{fig:feh_hist}
\end{figure}

Planet hosts are divided at $M_p=0.3\,M_J$ into low-mass-planet and giant-planet hosts, a common boundary between Neptune-like and Jupiter-like planets that is close to the mass at which runaway gas accretion begins and has been used in earlier HARPS-GTO abundance studies \citep{adibekyan2012overabundance,delgadoe2017chemical,swastik2022galactic}. In the full sample the host median $[\mathrm{Fe/H}]$ exceeds the non-host median by 0.15\,dex (0.13\,dex in the quality-screened sample of Figure~\ref{fig:feh_hist}), consistent with the well-established planet–metallicity correlation. The median effective temperature of planet hosts is also 30 K lower than that of non-hosts. Both differences matter for Th, because $[\mathrm{Th/Fe}]$ depends on $[\mathrm{Fe/H}]$ and the blends strengthen in cooler stars, so we compare hosts and non-hosts at fixed $[\mathrm{Fe/H}]$ and $T_{\rm eff}$ (Section~\ref{subsec:control}).

\section{Abundance Analysis}\label{sec:Data}

\subsection{Spectral synthesis and line list}\label{subsec:synthesis}

The spectra were corrected for radial velocity and continuum-normalized with \texttt{RASSINE}\footnote{\url{https://github.com/MichaelCretignier/Rassine_public}} \citep{2020A&A...640A..42C}. Th abundances were derived in 1D LTE with \texttt{Turbospectrum} \citep{1998A&A...330.1109A,2012ascl.soft05004P}, called through the \texttt{TSFitPy} interface\footnote{\url{https://github.com/TSFitPy-developers/TSFitPy}} \citep{2023A&A...669A..43G,2023MNRAS.525.3718S}, with MARCS model atmospheres \citep{2008A&A...486..951G} and molecular lines included. For each star we compute unbroadened synthetic spectra over 4018.60--4019.40\,\AA\ on a grid of $[\mathrm{Th/Fe}]$ from $-2.0$ to $+0.5$\,dex in steps of 0.05\,dex, interpolated linearly between grid points, and compute a Th-free model for the detection test. Instrumental ($R=115{,}000$), rotational, and macroturbulent broadening are applied with the \texttt{TSFitPy} convolution routines. We fit the 4018.94--4019.25\,\AA\ window by profile likelihood. At each $[\mathrm{Th/Fe}]$ the residual radial velocity (within $\pm3$\,km\,s$^{-1}$), the macroturbulent velocity (0--6\,km\,s$^{-1}$ with a Gaussian prior of $2\pm1$\,km\,s$^{-1}$), and a linear continuum correction (priors of 5\% on its level and 0.05\,\AA$^{-1}$ on its slope) are re-optimized. The normalized spectra require level corrections of 4--7\% at 4019\,\AA. Stellar parameters and the abundances of the blending elements (C, V, Cr, Mn, Co, Ni, Ce, Nd) are held at their HARPS-GTO values (Section~\ref{sec:Sample}). The noise per pixel is $\sigma_i=\sqrt{F_i}/(\mathrm{S/N})$, where $F_i$ is the normalized flux in pixel $i$ and S/N is that of the spectrum (Section~\ref{sec:Sample}), and when the reduced $\chi^2$ of the best fit, $\chi^2_\nu$, exceeds 1, all uncertainties are scaled by $\sqrt{\chi^2_\nu}$.

\begin{figure}
    \centering
    \includegraphics[width=\columnwidth]{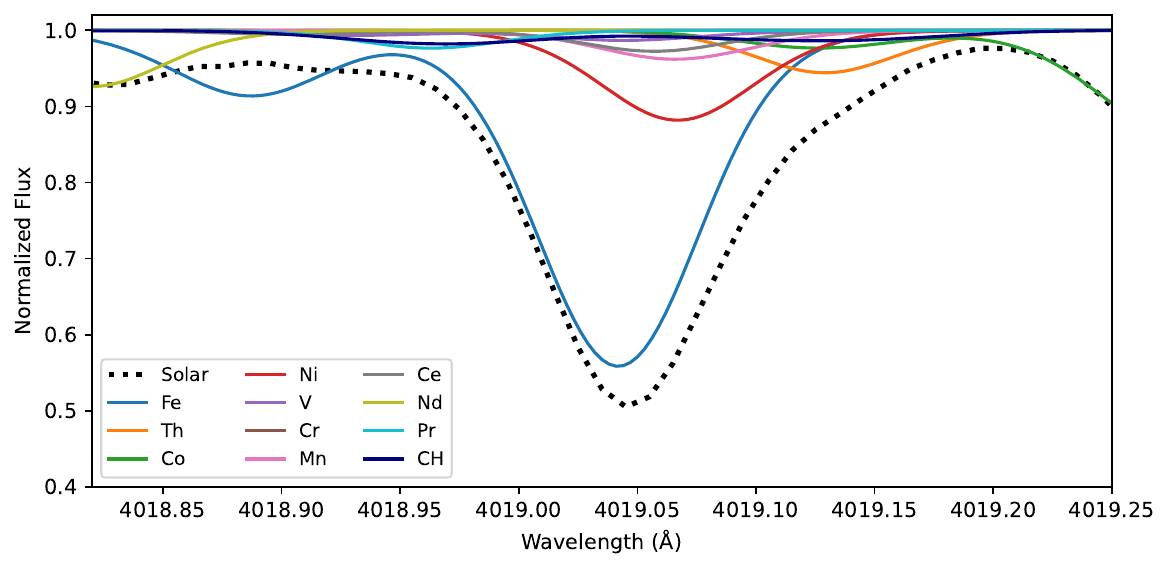}
    \caption{Synthetic spectra around the Th\,II 4019.129\,\AA\ feature, each showing the contribution of a single species computed for the solar atmosphere with the calibrated line list. The solar spectrum is overplotted as a dotted line. The atomic line list is given in Appendix~\ref{linelist}.}
    \label{fig:Solar_abundance}
\end{figure}

\begin{figure}
    \centering
    \includegraphics[width=0.95\columnwidth]{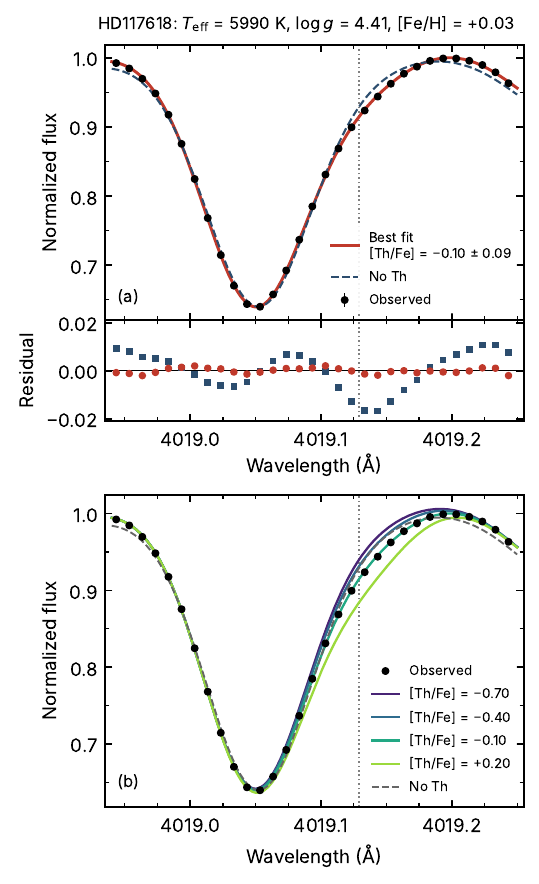}
    \caption{Spectral synthesis of the Th\,II 4019.129\,\AA\ region of HD\,117618 (S/N\,$=613$), over the fitted window. The upper panel shows the observed spectrum (points), best-fitting synthetic spectrum (red, $[\mathrm{Th/Fe}]=-0.10\pm0.09$, detected at $26\sigma$), and synthetic spectrum without the Th contribution (dashed). The inset below shows the residuals for the best-fitting model (red circles) and the Th-free model (blue squares). The lower panel shows the observed spectrum with models at fixed $[\mathrm{Th/Fe}]$ offsets from the best fit, all other parameters held at their best-fit values. The dotted vertical line marks the Th\,II wavelength.}
    \label{fig:fit_example}
\end{figure}

The atomic line list (Appendix~\ref{linelist}) is derived from \citet{saraf2023decoding} and has been updated to include VALD \citep{ryabchikova2015vald} values for V, Mn, Ni, Ce, Nd, Pr\,II 4018.963\,\AA, and Ce\,II 4018.900\,\AA, and hyperfine structure components for the Co\,I lines. The $\log gf$ of Th\,II is taken from the laboratory measurements provided by \citet{nilsson2002th}. The molecular lines are the $^{12}$CH and $^{13}$CH lines of the $A^2\Delta$--$X^2\Pi$ and $B^2\Sigma^-$--$X^2\Pi$ electronic band systems from \citet{masseron2014ch}. The relative contribution of each species in the solar spectrum is shown in Figure~\ref{fig:Solar_abundance}. The fit window is dominated by Fe\,I 4019.04\,\AA, blended with Ni\,I 4019.07\,\AA, and Th\,II produces a depression of about 6\%, comparable to the combined smaller blends of Mn, Ce, Pr, Co, V, and CH. Figure~\ref{fig:fit_example} shows an example fit.

Each blend enters the fit through its adopted HARPS-GTO abundance and its $\log gf$ from the solar calibration (Section~\ref{subsec:solarcal}), and no line is fitted independently. In particular, we do not derive a separate metallicity for this window from the dominant Fe\,I 4019.042\,\AA\ line. Instead, its strength is derived from the adopted $[\mathrm{Fe/H}]$ and the calibrated $\log gf$, while its position and width are determined by the same radial velocity and macroturbulence applied to the rest of the synthesis. The red wing of the Fe\,I line contains Ce\,II 4019.057\,\AA, Mn\,I 4019.066\,\AA, and Ni\,I 4019.067\,\AA, and the Th\,II line coincides with the nine components of the Co\,I 4019.13\,\AA\ hyperfine group (4019.110--4019.140\,\AA) and with V\,I 4019.134\,\AA. Their abundance uncertainties are propagated into the stellar-parameter term of the error budget (Section~\ref{subsec:solar}). Of the molecular lines, a $^{13}$CH B--X line at 4019.146\,\AA\ lies 0.017\,\AA\ from Th\,II, and we adopt the solar isotopic ratio ($^{12}$C/$^{13}$C\,$\approx89$), appropriate for unevolved dwarfs. While Galactic chemical evolution can yield lower $^{12}\mathrm{C}/^{13}\mathrm{C}$ ratios in younger stars, the resulting sensitivity to $^{13}\mathrm{CH}$ is accounted for in our line-list uncertainty tests. CN, OH, C$_2$, and MgH lines are not included. The only such lines that VALD lists inside the fit window are two weak CN lines. These line-list choices are tested in Section~\ref{subsec:solar} and Table~\ref{tab:blendtests}. 

\begin{deluxetable*}{lcccccc}[ht]
\tabletypesize{\small}
\tablecaption{Change in $[\mathrm{Th/Fe}]$ (dex) for changes to the line list and the fit window, in the Sun and, relative to the Sun, in the 624 quality-screened stars (median per $T_{\rm eff}$ bin).\label{tab:blendtests}}
\tablehead{\colhead{Change} & \colhead{Adopted $\sigma$} & \colhead{Sun} & \colhead{$<5300$\,K} & \colhead{5300--5600\,K} & \colhead{5600--6000\,K} & \colhead{$>6000$\,K}}
\startdata
Co\,I 4019.13 hyperfine group, $\log gf+0.1$ & 0.18 & $-0.041$ & $-0.070$ & $-0.042$ & $-0.010$ & $+0.013$ \\
V\,I 4019.134, $\log gf+0.1$ & 0.15 & $-0.002$ & $-0.007$ & $-0.002$ & $0.000$ & $+0.001$ \\
Ni\,I 4019.067, $\log gf+0.1$ & 0.016 & $-0.003$ & $+0.001$ & $-0.002$ & $-0.010$ & $-0.017$ \\
Mn\,I 4019.066, $\log gf+0.1$ & 0.037 & $+0.006$ & $-0.006$ & $-0.007$ & $-0.009$ & $-0.013$ \\
Fe\,I 4019.042, $\log gf+0.1$ & 0.008 & $-0.048$ & $+0.056$ & $+0.036$ & $-0.007$ & $-0.091$ \\
Ce\,II 4019.057, $\log gf+0.1$ & 0.059 & $+0.007$ & $-0.008$ & $-0.008$ & $-0.007$ & $-0.011$ \\
Pr\,II 4018.963, $\log gf+0.1$ & 0.062 & $+0.023$ & $-0.007$ & $-0.006$ & $-0.005$ & $-0.009$ \\
$^{13}$CH, $\log gf+0.3$ & 0.15 & $-0.050$ & $-0.032$ & $-0.025$ & $-0.004$ & $+0.012$ \\
Fe\,I red wing masked (4019.055--4019.100\,\AA) & \nodata & $-0.010$ & $-0.069$ & $-0.031$ & $-0.028$ & $-0.033$ \\
\hline
Line-list term (adopted $\sigma$, quadrature) & & & 0.13 & 0.08 & 0.04 & 0.04 \\
\enddata
\tablecomments{Stars per bin: 88, 142, 299, 95. The adopted $\sigma$ is the $\log gf$ uncertainty used for the line-list term (dex); a change of $\sigma$ moves $[\mathrm{Th/Fe}]$ by the tabulated value times $\sigma/0.1$ ($\sigma/0.3$ for $^{13}$CH). The line-list term of each star is the quadrature sum of its own changes; the table gives its median in each bin.}
\end{deluxetable*}

\subsection{Solar calibration and abundance ratios}\label{subsec:solarcal}

Since several blends coincide with the Th\,II line, we calibrated their oscillator strengths ($\log gf$) on the Sun. The solar reference spectrum is a co-addition of ten night-time HARPS spectra of the Moon from the ESO archive, shifted to the solar rest frame, with S/N $=546$ near 4019\,\AA. Holding $[\mathrm{Th/Fe}]$ at the solar value and adopting $T_{\rm eff}=5772\pm20$\,K, $\log g=4.44\pm0.02$, $[\mathrm{Fe/H}]=0.00\pm0.02$, and $v_{\rm mic}=1.00\pm0.05$\,km\,s$^{-1}$, we fitted the $\log gf$ of eleven lines or hyperfine groups, with Gaussian priors of 0.1--0.3\,dex around the laboratory and VALD values. Two weak Kurucz Fe\,I lines\footnote{\url{http://kurucz.harvard.edu/linelists.html}} were included with a broad prior. Re-fitting the Sun with the calibrated list returns $[\mathrm{Th/Fe}]_\odot=-0.01\pm0.04$\,dex. This is only a convergence check, since the solar Th abundance was fixed in the calibration, and all $[\mathrm{Th/Fe}]$ values are differential to the Sun by construction.

\begin{deluxetable*}{llcccccccccc}[ht]
\tabletypesize{\scriptsize}
\tablecaption{Sample used in this analysis. The complete 823-star table is published in machine-readable form; a portion is shown here for guidance regarding its form and content.\label{tab:mrt_preview}}
\tablehead{
\colhead{Class} & \colhead{Star} & \colhead{$T_{\rm eff}$} & \colhead{$\log g$} & \colhead{[Fe/H]} & \colhead{[Th/Fe]} & \colhead{$\sigma_{\rm det}$} & \colhead{[Cr/Fe]} & \colhead{[Si/Fe]} & \colhead{[Mg/Fe]} & \colhead{[Eu/Fe]} & \colhead{$M_p^{\rm max}$} \\
\colhead{} & \colhead{} & \colhead{(K)} & \colhead{(dex)} & \colhead{(dex)} & \colhead{(dex)} & \colhead{} & \colhead{(dex)} & \colhead{(dex)} & \colhead{(dex)} & \colhead{(dex)} & \colhead{($M_J$)}
}
\startdata
H & HD564    & 5902 & 4.53 & $-0.20$ & $-0.12\pm0.15$ & 6.5  & $+0.009$ & $+0.018$ & $+0.037$ & $+0.04$ & 0.3300 \\
H & HD10700  & 5310 & 4.44 & $-0.52$ & $+0.04\pm0.15$ & 14.6 & $+0.020$ & $+0.156$ & $+0.237$ & $+0.29$ & 0.0124 \\
H & HD100777 & 5536 & 4.33 & $+0.25$ & $-0.16\pm0.28$ & 5.7  & $+0.011$ & $+0.086$ & $+0.037$ & $-0.02$ & 1.1600 \\
H & HD160691 & 5780 & 4.27 & $+0.30$ & $-0.13\pm0.14$ & 10.4 & $+0.004$ & $+0.013$ & $+0.020$ & $-0.03$ & 2.2622 \\
\enddata
\tablecomments{$\sigma_{\rm det}$ is the detection significance of the Th\,II feature; the quoted [Th/Fe] uncertainty is the total of the statistical, stellar-parameter, window, and line-list terms (Section~\ref{subsec:solar}). $M_p^{\rm max}$ is the minimum mass of the most massive known planet in the NASA Exoplanet Archive. Abundance sources are given in Section~\ref{subsec:solarcal}. The full table also lists the individual uncertainty terms, quality flags, the four $[\mathrm{Th}/X]$ ratios, stellar ages, and Galactic population tags.}
\end{deluxetable*}

The $[\mathrm{Th}/X]$ ratios for $X\in\{\mathrm{Fe,Cr,Si,Mg}\}$ use the meteoritic solar abundances of \citet{2009ARA&A..47..481A} ($A(\mathrm{Th})_\odot=0.06$, $A(\mathrm{Fe})_\odot=7.45$, $A(\mathrm{Cr})_\odot=5.64$, $A(\mathrm{Si})_\odot=7.51$, $A(\mathrm{Mg})_\odot=7.53$). Cr (from Cr\,I lines), Si, and Mg abundances are taken from \citet{adibekyan2012chemical}. Eu abundances are taken from \citet{delgadoe2017chemical} and are based on a single Eu\,II line per star, with a median uncertainty of 0.08\,dex. In the quality-screened sample (Section~\ref{subsec:solar}), Eu is available for 425 stars (111 hosts, 314 non-hosts), and ages from \citet{delgadog2019abundance} for 556 stars (121 hosts, 435 non-hosts). Table~\ref{tab:mrt_preview} shows a portion of the per-star results, and the full table for all 823 stars, with every uncertainty term, is available in machine-readable form.

\subsection{Error budget, detection significance, and quality screening}\label{subsec:solar}

Each Th measurement carries four uncertainty components, combined in quadrature. (i) The statistical term is the asymmetric interval from the $\chi^2$ profile around the best fit. (ii) The stellar-parameter term is the quadrature sum of the Th shifts produced by perturbing $T_{\rm eff}$, $\log g$, $[\mathrm{Fe/H}]$, $v_{\rm mic}$, $v\sin i$, and the abundances of the eight blending species (C, V, Cr, Mn, Co, Ni, Ce, Nd) by their $1\sigma$ uncertainties, one at a time. (iii) The window term is the rms deviation of the best-fit Th across three alternative fitting windows, which drop the blue wing (below 4019.080\,\AA), drop the red wing (above 4019.170\,\AA), or narrow the window to 4019.000--4019.200\,\AA. (iv) The line-list term covers errors in the blend $\log gf$ values, and is described below. Within the parameter term, $[\mathrm{Fe/H}]$ dominates (a median 0.027\,dex per $1\sigma$), and the $[\mathrm{Co/H}]$ uncertainty contributes a median 0.005\,dex.

For the line-list term we refitted the Sun and every star with the $\log gf$ of each main blend raised by 0.1\,dex and the $^{13}$CH lines raised by 0.3\,dex (Table~\ref{tab:blendtests}). Because all abundances are differential to the Sun, only each star's change relative to the Sun's counts. These changes are scaled to the $\log gf$ uncertainty and summed in quadrature. The uncertainty combines the calibration prior with the constraint from the solar spectrum (Table~\ref{tab:blendtests}, second column). It is largest for the Co\,I hyperfine group (0.18\,dex), which the Sun cannot separate from Th and which spans the 0.13\,dex between its solar and laboratory values. The term is dominated by Co\,I, whose neutral lines strengthen in cool stars (Table~\ref{tab:blendtests}, last row). In the quality-screened sample the median statistical, parameter, window, and line-list terms are 0.06, 0.05, 0.14, and 0.05\,dex, and the median total is 0.18\,dex. The window term is the largest component for 79\% of stars, while the line-list term is the largest for 12\% of stars. The robust scatter of $[\mathrm{Th/Fe}]$ at fixed $[\mathrm{Fe/H}]$ and $T_{\rm eff}$ is 0.09\,dex, half the median total uncertainty, so the quoted uncertainties are conservative (Section~\ref{subsec:GCE}). Most of the difference arises from the window term, which mainly reflects shifts common to most stars when either wing of the line is dropped.

The same tests cover blends missing from the line list and the shape of the Fe\,I line. Adding the VALD CN, OH, C$_2$, and MgH lines changes $[\mathrm{Th/Fe}]$ by a median 0.0004\,dex (at most 0.017\,dex). The $^{13}$CH and Fe\,I red-wing tests are shown in Table~\ref{tab:blendtests}. Masking the red wing (where a convective asymmetry would matter most) changes $[\mathrm{Th/Fe}]$ by less than the median window term.

Since hosts and non-hosts differ in composition, we repeated the host comparison of Section~\ref{subsec:control} with each star's own change added to its $[\mathrm{Th/Fe}]$. An error of one adopted uncertainty in the $\log gf$ of V\,I or $^{13}$CH, or masking the Fe\,I red wing, gives an offset at fixed $[\mathrm{Fe/H}]$ and $T_{\rm eff}$ between $-0.018$ and $-0.039$\,dex ($-0.031$\,dex without these changes). The Co\,I $\log gf$ matters more. At fixed $T_{\rm eff}$ and $[\mathrm{Fe/H}]$, a stronger Co\,I line lowers $[\mathrm{Th/Fe}]$ more in stars with higher $[\mathrm{Co/Fe}]$ and higher $\log g$, and the hosts are Co-rich (median $[\mathrm{Co/Fe}]=+0.06$, against $+0.03$ for non-hosts). The solar calibration lowered the total $\log gf$ of this group by 0.13\,dex from the laboratory value of $-2.270\pm0.040$ \citep{lawler1990contamination}, because it held the solar Th abundance fixed (Section~\ref{subsec:solarcal}). Scaling each star's change linearly to the laboratory value gives a host offset of $-0.057\pm0.016$\,dex, a $[\mathrm{Th/Fe}]$ vs. $[\mathrm{Fe/H}]$ slope of $-0.29$, and a $[\mathrm{Th/Mg}]$ slope of $-0.05$. The Co\,I $\log gf$ is therefore the dominant systematic, moving the host offset between $-0.031$ and $-0.057$\,dex and the slope between $-0.22$ and $-0.29$. At fixed $[\mathrm{Fe/H}]$, the $[\mathrm{Th/Fe}]$ of non-hosts also rises with $T_{\rm eff}$ (Section~\ref{subsec:caveats}), so we include $T_{\rm eff}$ in all controlled comparisons.

We validate the statistical term with injection-recovery trials. For each star we generate 300 noise realizations of the best-fit model and 300 of the Th-free model and refit them. The median fraction of best-fit realizations recovered within the quoted $1\sigma$ statistical interval is 0.69, close to the nominal 0.68, and the median recovery bias is 0.004\,dex. The detection significance is $\sigma_{\rm det}=\sqrt{\Delta\chi^2}$ between the best fit and the Th-free model, after the $\chi^2_\nu$ scaling. Th is considered detected in a star if $\Delta\chi^2\geq9$ ($\sigma_{\rm det}\geq3$) and the best fit is not at the lower edge of the grid.

We excluded stars from our analysis whose best fit lies at either edge of the $[\mathrm{Th/Fe}]$ grid, whose injection-recovery coverage of the $1\sigma$ interval is below 0.6, whose median recovery bias exceeds half the recovery scatter, or for which more than 1\% of the Th-free realizations produce a detection.
Among these 823 stars, 630 are detected, of which 624 pass these cuts (129 hosts and 495 non-hosts). We refer to these as the quality-screened sample. Most fits have $\chi^2_\nu>2$ (82\% of the quality-screened sample, 97\% of those with S/N\,$>500$), which we attribute to residual line-list and continuum imperfections at the sub-percent level. We retain these stars, since their window, parameter, and line-list terms already absorb this model sensitivity.

\section{Results}\label{sec:Result}

We now turn to the three questions posed in Section~\ref{sec:Intro}, namely how Th evolves in the Galactic disk (Section~\ref{subsec:GCE}), whether planet hosts differ from non-hosts (Sections~\ref{subsec:host_v_nonhost} and \ref{subsec:control}), and whether $[\mathrm{Th/Eu}]$ records the decay of $^{232}$Th (Section~\ref{subsec:TheEu}). Unless noted otherwise, we use the 624 quality-screened stars. Abundance trends are fitted by Huber robust regression \citep{huber1964robust} with bootstrap slope uncertainties, and hosts are compared with non-hosts using Mann--Whitney U and Kolmogorov--Smirnov tests.

\subsection{Galactic chemical evolution of thorium}\label{subsec:GCE}

\begin{figure*}[!t]
\centering
\includegraphics[width=0.75\textwidth]{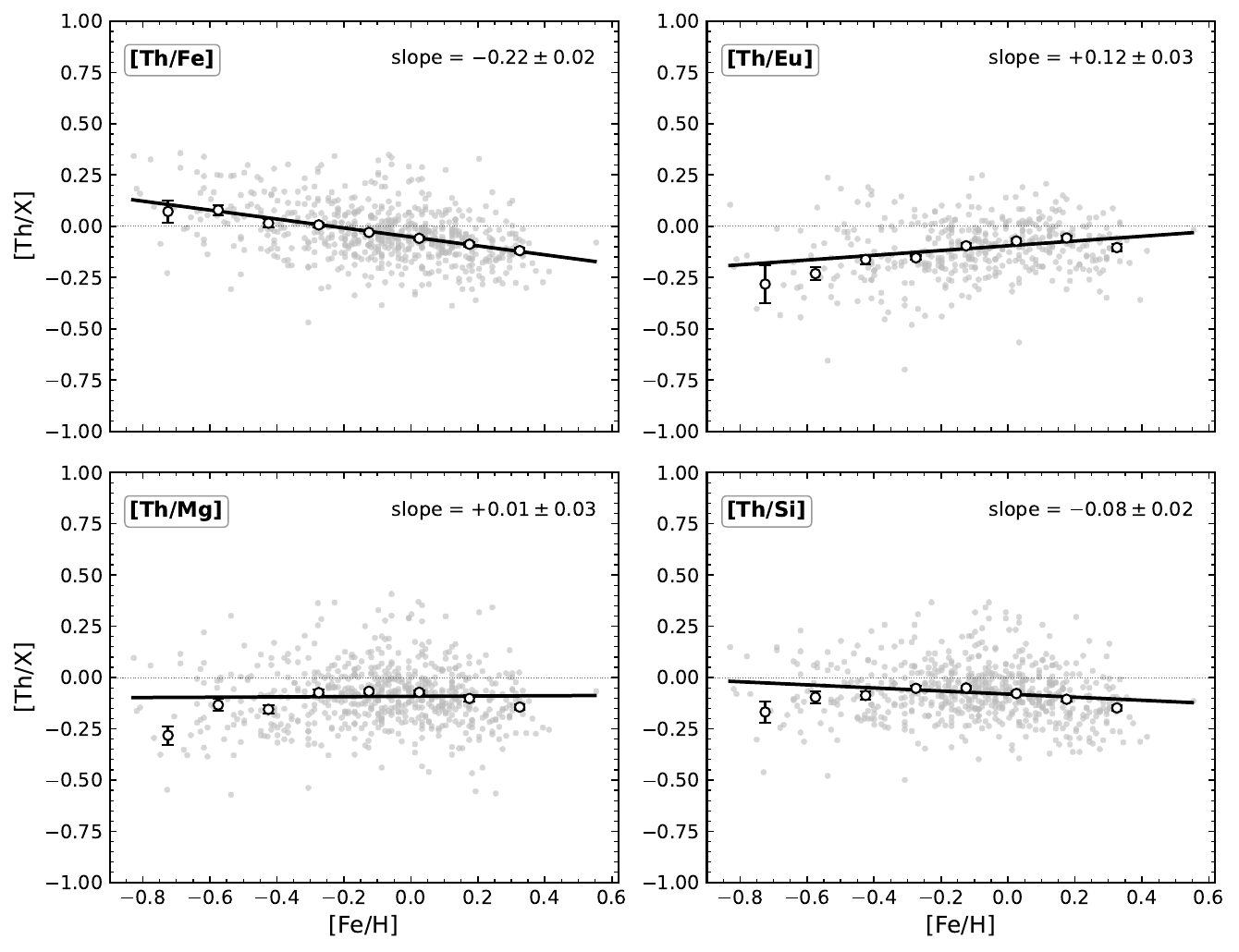}
\caption{$[\mathrm{Th}/X]$ versus $[\mathrm{Fe/H}]$ for $X\in\{\mathrm{Fe,Eu,Mg,Si}\}$ in the quality-screened sample ($N=624$: 129 hosts, 495 non-hosts; 425 stars with Eu). Gray points are individual stars, open circles are bin medians with $1.4826\,\mathrm{MAD}/\sqrt{N}$ uncertainties, and the solid line is the Huber fit, whose slope is given in each panel. The dotted line marks the solar value.}
\label{fig:thx_feh_full}
\end{figure*}

Figure~\ref{fig:thx_feh_full} shows the variation of $[\mathrm{Th}/X]$ with $[\mathrm{Fe/H}]$. The Huber fit gives a negative trend for $[\mathrm{Th/Fe}]$, with a slope of $-0.22\pm0.02$, while the trend is weaker for $[\mathrm{Th/Si}]$ ($-0.08\pm0.02$) and nearly flat for $[\mathrm{Th/Mg}]$ ($+0.01\pm0.03$). $[\mathrm{Th/Cr}]$ (not shown) follows $[\mathrm{Th/Fe}]$ ($-0.21\pm0.02$) because Cr tracks Fe. These slopes describe present-day abundances and are not corrected for decay since the stars formed. The robust scatter of $[\mathrm{Th/Fe}]$ about its trend is 0.10\,dex, or 0.09\,dex at fixed $[\mathrm{Fe/H}]$ and $T_{\rm eff}$, and that of $[\mathrm{Th/Mg}]$ and $[\mathrm{Th/Si}]$ is 0.13 and 0.12\,dex. $[\mathrm{Th/Eu}]$ rises with $[\mathrm{Fe/H}]$, with a slope of $+0.12\pm0.03$ and a scatter of 0.12\,dex in the 425 stars with Eu. In solar twins, \citet{botelho2019thorium} found $[\mathrm{Th/Fe}]$ slopes of $-0.11\pm0.04$ as observed and $-0.34\pm0.05$ after correcting for decay since the stars formed, and our slope lies between the two. \citet{mishenina2022enrichment} found $[\mathrm{Th/Fe}]$ declining more steeply than $[\mathrm{Eu/Fe}]$ in disk dwarfs, whereas in our sample $[\mathrm{Th/Fe}]$ declines less steeply than $[\mathrm{Eu/Fe}]$ ($-0.33\pm0.02$, Section~\ref{subsec:TheEu}).

\begin{figure*}[!t]
\centering
\includegraphics[width=0.75\textwidth]{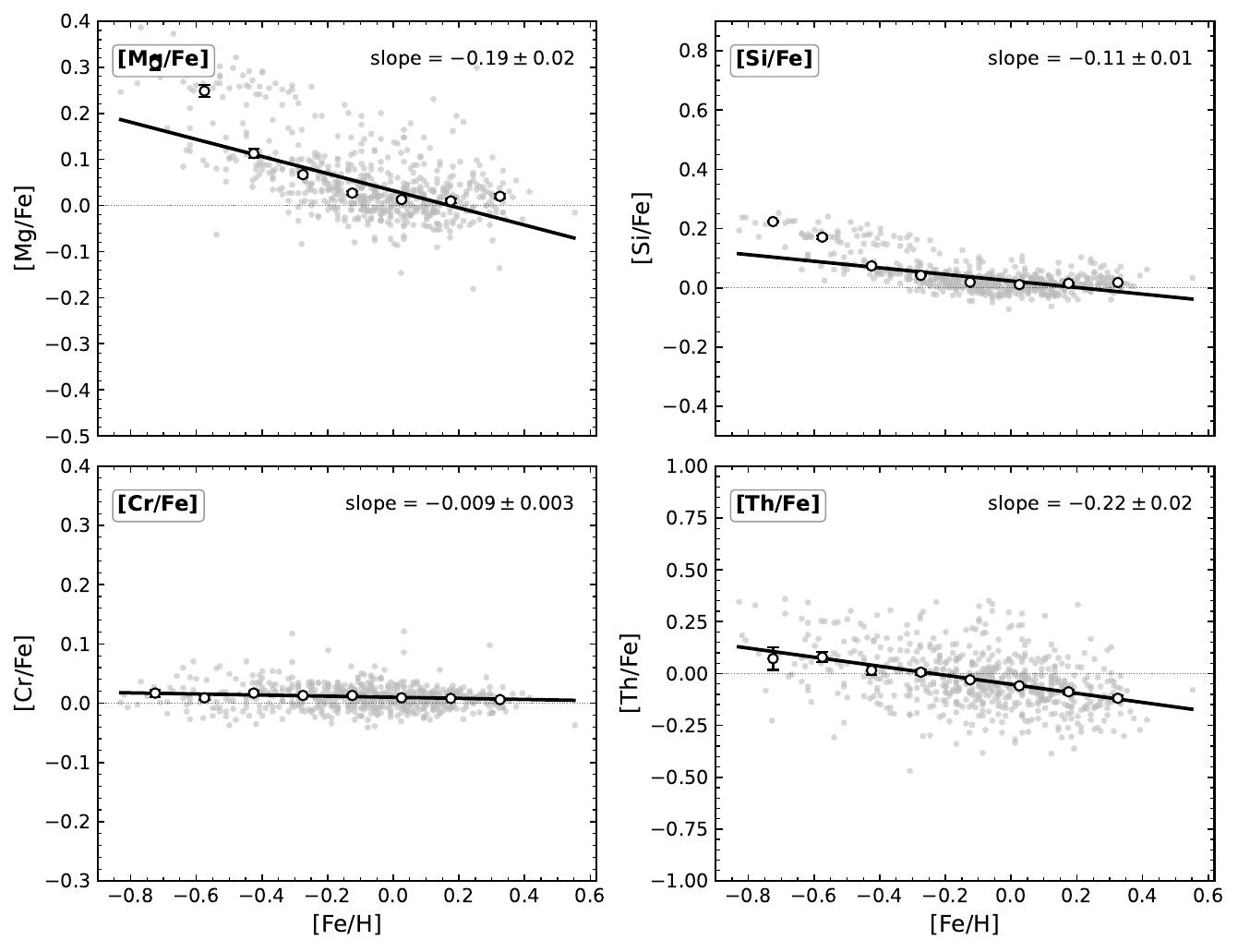}
\caption{$[X/\mathrm{Fe}]$ versus $[\mathrm{Fe/H}]$ for $X\in\{\mathrm{Mg,Si,Cr,Th}\}$ in the quality-screened sample. Symbols as in Figure~\ref{fig:thx_feh_full}. Mg and Si show the negative slopes typical of $\alpha$-element evolution in the disk, Cr declines only slightly, and Th declines at a rate similar to Mg.}
\label{fig:xfe_feh}
\end{figure*}

Figure~\ref{fig:xfe_feh} places Th alongside the lighter elements. The $\alpha$ elements Mg ($-0.19\pm0.02$) and Si ($-0.11\pm0.01$) show the moderate negative slopes of disk $\alpha$-element evolution, Cr ($-0.009\pm0.003$) tracks Fe, and $[\mathrm{Th/Fe}]$ ($-0.22\pm0.02$) declines at a rate similar to that of $[\mathrm{Mg/Fe}]$. The flat $[\mathrm{Th/Mg}]$ relation follows directly, because Th and Mg are diluted by the same late-time Type Ia Fe contribution, consistent with Th being produced on timescales comparable to core-collapse $\alpha$-element nucleosynthesis.

\subsection{Planet hosts versus non-hosts}\label{subsec:host_v_nonhost}

\begin{figure*}[t!]
\centering
\includegraphics[width=0.9\textwidth]{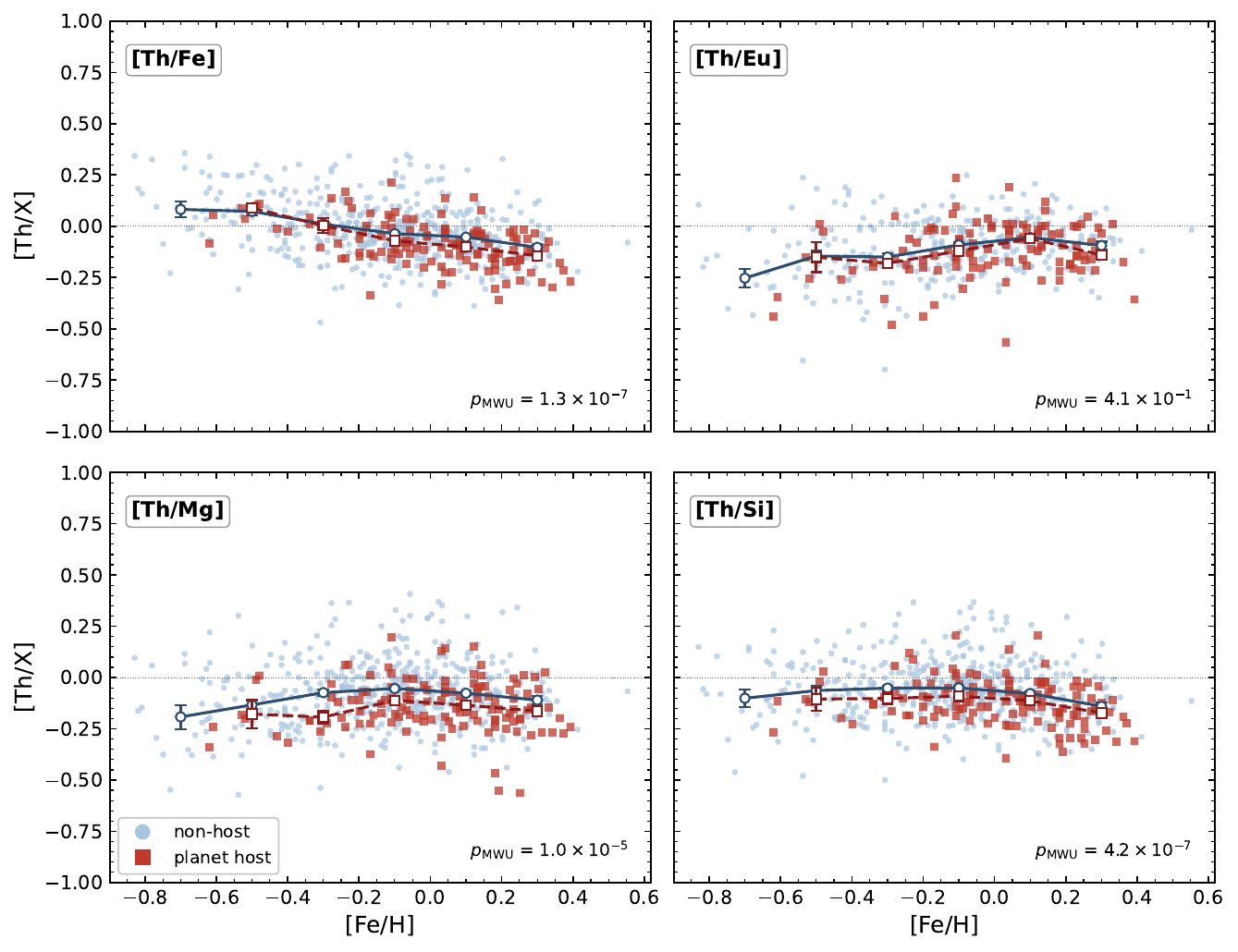}
\caption{$[\mathrm{Th}/X]$ ($X=$ Fe, Eu, Mg, Si) versus $[\mathrm{Fe/H}]$ for planet hosts ($N=129$, red squares; 111 with Eu) and non-hosts ($N=495$; 314 with Eu, blue circles) in the quality-screened sample. Lines connect bin medians for each class. Mann--Whitney $p$-values for the two distributions are given in each panel.}
\label{fig:host_nonhost}
\end{figure*}

\begin{figure*}[t!]
\centering
\includegraphics[width=0.9\textwidth]{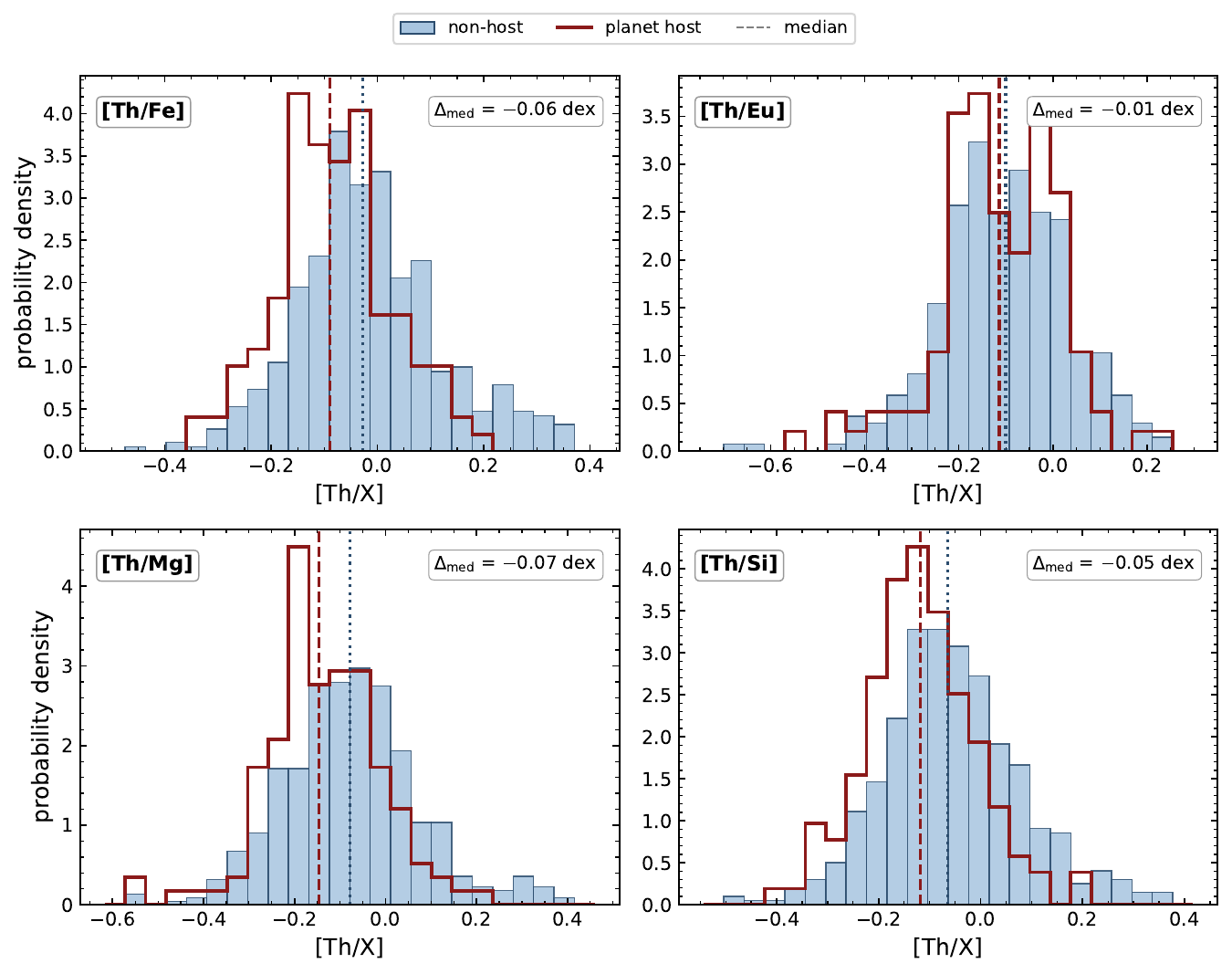}
\caption{Normalized histograms of $[\mathrm{Th}/X]$ ($X=$ Fe, Eu, Mg, Si) for hosts ($N=129$, red step) and non-hosts ($N=495$, blue filled); the $[\mathrm{Th/Eu}]$ panel uses the 111 hosts and 314 non-hosts with Eu. Vertical lines mark the medians; the median difference $\Delta_{\rm med}\equiv\mathrm{med}_{\rm host}-\mathrm{med}_{\rm NH}$ is given in each panel.}
\label{fig:thx_hist_3sample}
\end{figure*}

\begin{figure*}[t!]
\centering
\includegraphics[width=\textwidth]{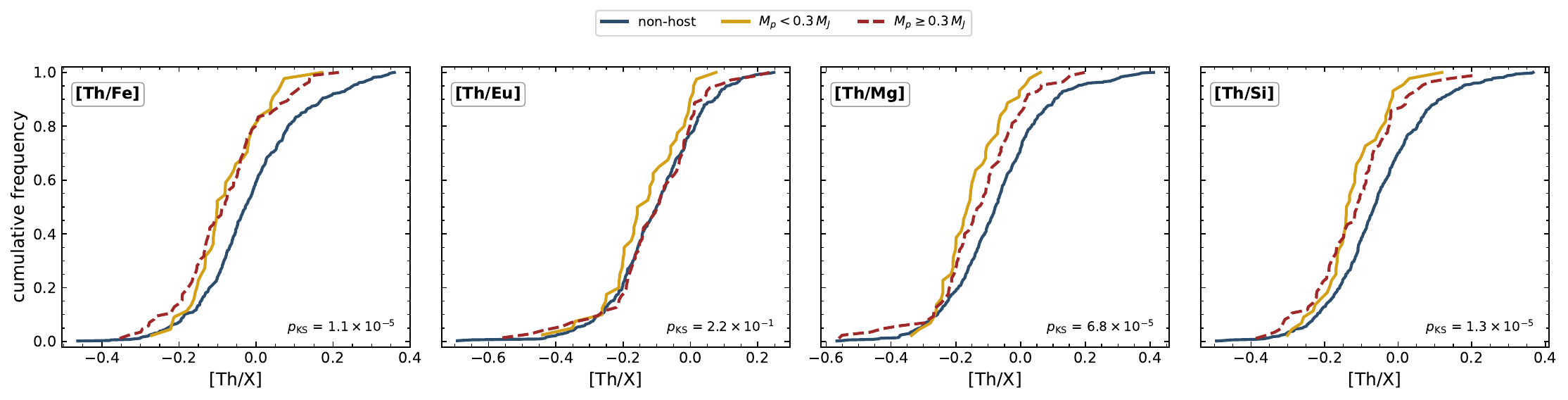}
\caption{Cumulative distributions of $[\mathrm{Th}/X]$ ($X=$ Fe, Eu, Mg, Si) for non-hosts ($N=495$), low-mass-planet hosts ($N=44$), and giant-planet hosts ($N=85$). Kolmogorov--Smirnov $p$-values for all hosts versus non-hosts are given in each panel.}
\label{fig:thx_cdf_3sample}
\end{figure*}

Figure~\ref{fig:host_nonhost} compares hosts and non-hosts in the $[\mathrm{Th}/X]$ vs. $[\mathrm{Fe/H}]$ plane, and Figures~\ref{fig:thx_hist_3sample} and \ref{fig:thx_cdf_3sample} show the corresponding distributions. The raw host-minus-non-host median differences are $-0.06$, $-0.05$, and $-0.07$\,dex for $X=$ Fe, Si, and Mg, with Mann--Whitney and Kolmogorov--Smirnov $p<10^{-4}$, and $-0.01$\,dex for $X=$ Eu ($p=0.41$), for which the comparison at fixed $[\mathrm{Fe/H}]$ and $T_{\rm eff}$ is given in Section~\ref{subsec:TheEu}. Part of these differences reflects the GCE relation, because the quality-screened hosts are 0.13\,dex more metal-rich than the non-hosts at the median, which, combined with the $[\mathrm{Th/Fe}]$ vs. $[\mathrm{Fe/H}]$ slope, accounts for $-0.03$\,dex of the $[\mathrm{Th/Fe}]$ difference. The comparison at fixed $[\mathrm{Fe/H}]$ and $T_{\rm eff}$ is given in Section~\ref{subsec:control}.

Within the hosts, the 44 quality-screened stars with only low-mass planets and the 85 with at least one giant planet agree in all four ratios (Figure~\ref{fig:thx_cdf_3sample}). The low-mass-planet hosts lie lower by 0.020--0.048\,dex, with Mann--Whitney $p\geq0.15$. With only 44 low-mass-planet hosts, a planet-mass dependence smaller than $\sim$0.1\,dex cannot be detected.
\subsection{Metallicity- and stellar-parameter-controlled analysis}\label{subsec:control}

To separate any host signal from the GCE relation, we compute residuals
\begin{equation}
\Delta[\mathrm{Th}/X]\equiv[\mathrm{Th}/X]-\left(a_X^{\rm NH}\,[\mathrm{Fe/H}]+b_X^{\rm NH}\right),
\label{eq:residual}
\end{equation}
where $a_X^{\rm NH}$ and $b_X^{\rm NH}$ are least-squares coefficients fitted to the non-hosts only, so that the hosts under test do not influence the baseline. We then add $T_{\rm eff}$ and age as further covariates, and finally restrict the sample to the chemically defined thin disk of \citet{adibekyan2012chemical}.

\begin{figure}[t!]
\centering
\includegraphics[width=\columnwidth]{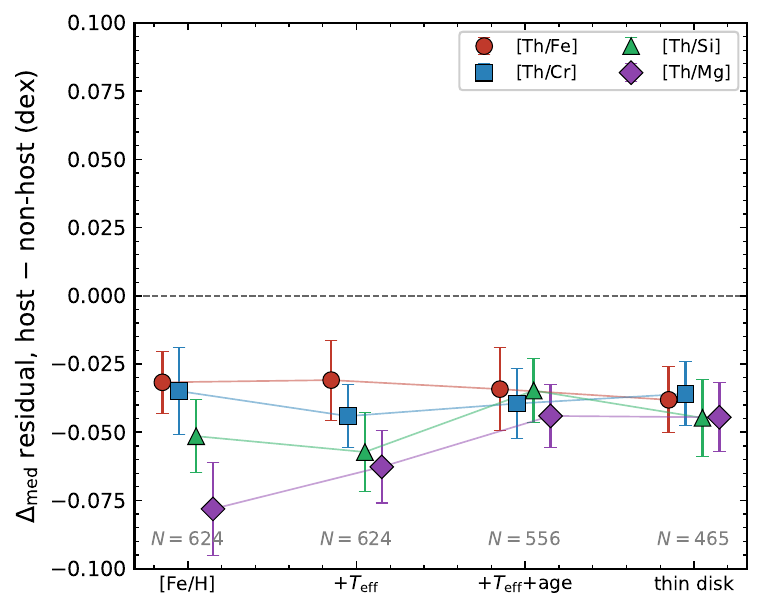}
\caption{Host-minus-non-host difference of the median $[\mathrm{Th}/X]$ residual under progressively stricter non-host baselines: $[\mathrm{Fe/H}]$ only; $[\mathrm{Fe/H}]+T_{\rm eff}$; $[\mathrm{Fe/H}]+T_{\rm eff}+$age; and the last restricted to thin-disk stars. Error bars are bootstrap $1\sigma$ uncertainties. The number of stars in each comparison is given at the bottom.}
\label{fig:robustness}
\end{figure}

The results are shown in Figure~\ref{fig:robustness} and Table~\ref{tab:robust}. With $[\mathrm{Fe/H}]$ and $T_{\rm eff}$ as the baseline, the $[\mathrm{Th/Fe}]$ residuals of hosts lie $0.031\pm0.014$\,dex below those of non-hosts, with a 95\% bootstrap interval of $[-0.061,-0.012]$\,dex, and the Mann--Whitney test, which uses the full residual distributions rather than only the medians, gives $p=2\times10^{-4}$. Planet hosts are therefore Th-poor relative to non-hosts of the same metallicity and temperature. Adding age, or restricting to the thin disk, gives $-0.034\pm0.015$ and $-0.038\pm0.012$\,dex, and $[\mathrm{Th/Cr}]$ gives $-0.044\pm0.011$\,dex (Table~\ref{tab:robust}). The larger deficits in $[\mathrm{Th/Si}]$ and $[\mathrm{Th/Mg}]$ do not indicate additional Th depletion. At the same $[\mathrm{Fe/H}]$ and $T_{\rm eff}$, hosts have $[\mathrm{Mg/Fe}]$ and $[\mathrm{Si/Fe}]$ higher than non-hosts by $0.028\pm0.007$ and $0.021\pm0.004$\,dex, the known $\alpha$-element enhancement of planet hosts \citep{adibekyan2012overabundance}, which lowers $[\mathrm{Th/Mg}]$ and $[\mathrm{Th/Si}]$ by the same amount.

\begin{deluxetable*}{lccccc}[ht]
\tabletypesize{\small}
\tablecaption{Host-minus-non-host difference of the median residual (dex), with bootstrap $1\sigma$ uncertainty and FDR-adjusted Mann--Whitney $p$-value, under progressively stricter non-host baselines.\label{tab:robust}}
\tablehead{\colhead{Control} & \colhead{$N$ (H/NH)} & \colhead{$[\mathrm{Th/Fe}]$} & \colhead{$[\mathrm{Th/Cr}]$} & \colhead{$[\mathrm{Th/Si}]$} & \colhead{$[\mathrm{Th/Mg}]$}}
\startdata
$[\mathrm{Fe/H}]$ only          & 624 (129/495) & $-0.032\pm0.011$ ($<0.01$) & $-0.035\pm0.015$ ($<0.01$) & $-0.051\pm0.014$ ($<0.01$) & $-0.078\pm0.017$ ($<0.01$) \\
$+\,T_{\rm eff}$                & 624 (129/495) & $-0.031\pm0.014$ ($<0.01$) & $-0.044\pm0.011$ ($<0.01$) & $-0.057\pm0.014$ ($<0.01$) & $-0.063\pm0.013$ ($<0.01$) \\
$+\,T_{\rm eff}+\mathrm{age}$   & 556 (121/435) & $-0.034\pm0.015$ ($<0.01$) & $-0.039\pm0.013$ ($<0.01$) & $-0.035\pm0.011$ ($<0.01$) & $-0.044\pm0.012$ ($<0.01$) \\
Thin disk, all controls         & 465 (102/363) & $-0.038\pm0.012$ ($<0.01$) & $-0.036\pm0.011$ ($<0.01$) & $-0.045\pm0.014$ ($<0.01$) & $-0.045\pm0.013$ ($<0.01$) \\
\enddata
\tablecomments{$N$ is the number of quality-screened stars with the required covariates. FDR adjustment follows \citet{benjamini1995controlling} across the four ratios in each row.}
\end{deluxetable*}

The offset depends on $T_{\rm eff}$. Refitting the baseline within each $T_{\rm eff}$ bin gives $-0.058\pm0.036$, $-0.034\pm0.025$, $-0.001\pm0.018$, and $-0.147\pm0.038$\,dex below 5300\,K, at 5300--5600\,K, at 5600--6000\,K, and above 6000\,K, for 18, 31, 61, and 19 hosts. The four values are not mutually consistent ($\chi^2=12.6$ for three degrees of freedom, $p=0.005$), and their pattern follows the sensitivity to the line list, which is largest for Co\,I in the coolest stars and for Fe\,I in the hottest stars (Table~\ref{tab:blendtests}). The 5600--6000\,K bin, which holds the most stars and the smallest systematics, shows no offset. Without the stars above 6000\,K the offset is $-0.028\pm0.012$\,dex, unchanged in size but less significant (Mann--Whitney $p=0.045$), and in the 356 stars with S/N\,$\geq300$ it is $-0.026\pm0.014$\,dex ($p=0.11$). The significance of the host offset therefore rests largely on the hottest stars, and a $T_{\rm eff}$-dependent line-list systematic that correlates with host composition cannot be excluded.

\subsection{$[\mathrm{Th}/\mathrm{Eu}]$ as an internal $r$-process diagnostic}\label{subsec:TheEu}

Eu and Th are both $r$-process elements, but Eu is stable while $^{232}$Th decays with $\tau_{1/2}=14.05$\,Gyr. If both are produced in a fixed ratio, $[\mathrm{Th/Eu}]$ should decline with stellar age at $\log_{10}(1/2)/\tau_{1/2}=-0.021$\,dex\,Gyr$^{-1}$. The Th/Eu production ratio may, however, differ between $r$-process sites \citep{cowan2021origin,2025A&A...694A.180M}, in which case $[\mathrm{Th/Eu}]$ also reflects changes in the mix of $r$-process sources over Galactic history.

\begin{figure}
\centering
\includegraphics[width=\columnwidth]{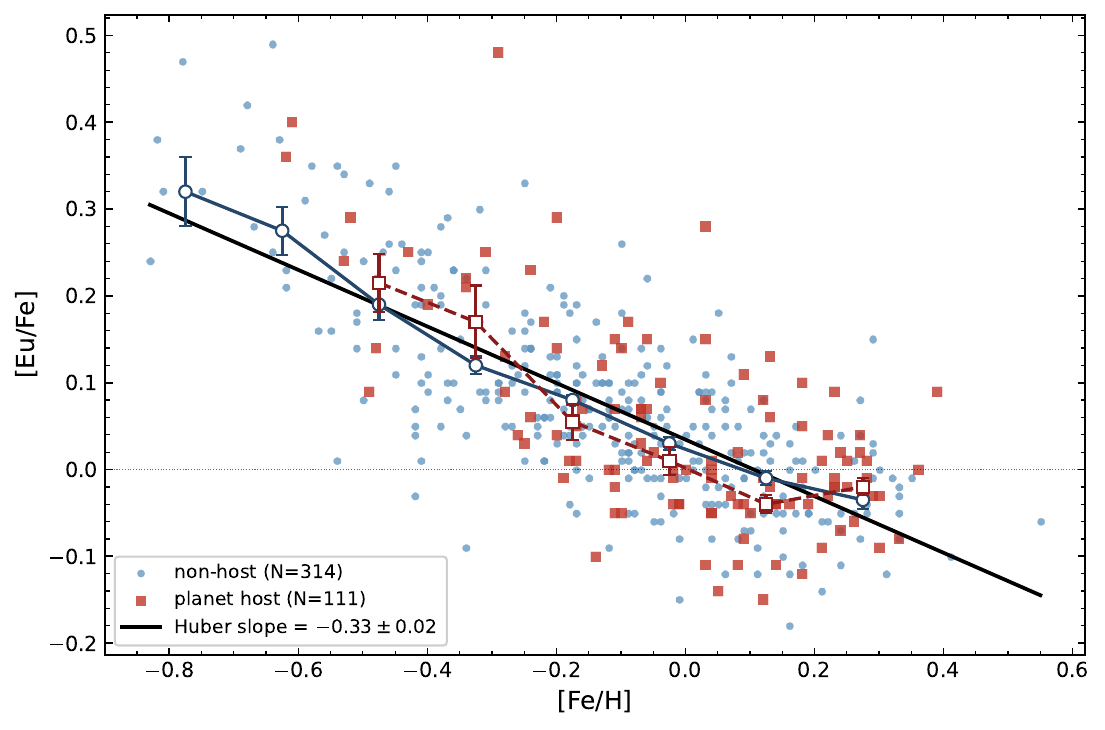}
\caption{$[\mathrm{Eu/Fe}]$ versus $[\mathrm{Fe/H}]$ for quality-screened stars with Eu measurements (111 hosts, 314 non-hosts). The disk rise of $[\mathrm{Eu/Fe}]$ toward low metallicity is recovered (Huber slope $-0.33\pm0.02$), and hosts and non-hosts follow the same relation.}
\label{fig:eufe_feh}
\end{figure}

\begin{figure}
\centering
\includegraphics[width=\columnwidth]{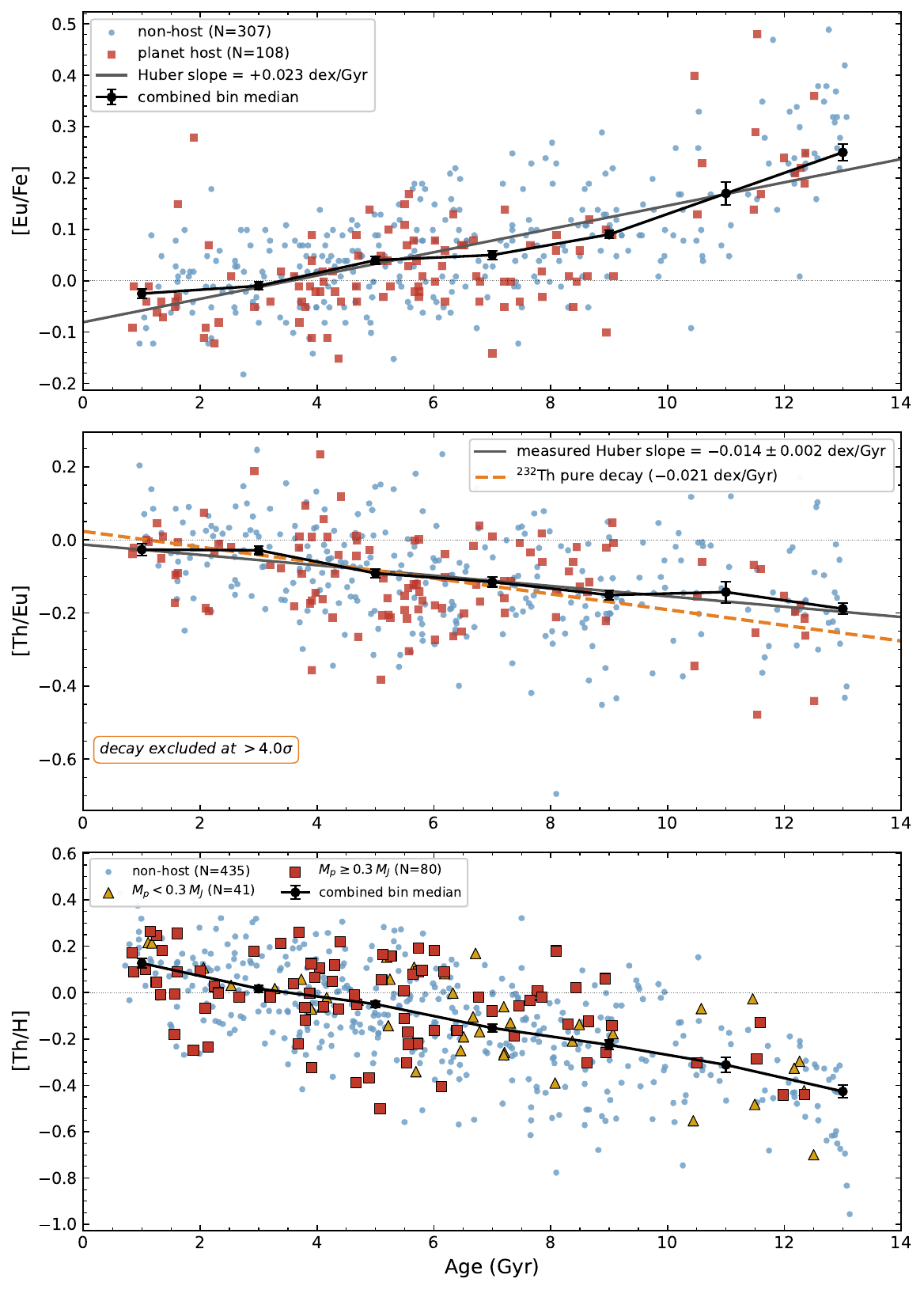}
\caption{Age dependence of three ratios in the quality-screened sample, using ages from \citet{delgadog2019abundance}. Black symbols connected by lines are bin medians. \emph{Top:} $[\mathrm{Eu/Fe}]$, rising with age (Huber slope $+0.023\pm0.001$\,dex\,Gyr$^{-1}$). \emph{Middle:} $[\mathrm{Th/Eu}]$, declining at $-0.014\pm0.002$\,dex\,Gyr$^{-1}$ (gray line); the orange dashed line shows the pure $^{232}$Th decay slope of $-0.021$\,dex\,Gyr$^{-1}$. \emph{Bottom:} $[\mathrm{Th/H}]$, with hosts split into low-mass-planet (gold triangles) and giant-planet (red squares) hosts.}
\label{fig:age_diags}
\end{figure}

Figure~\ref{fig:eufe_feh} recovers the standard disk $[\mathrm{Eu/Fe}]$ versus $[\mathrm{Fe/H}]$ relation, with hosts and non-hosts following the same trend. Figure~\ref{fig:age_diags} shows three ratios against age for the 415 stars with Eu and age. $[\mathrm{Eu/Fe}]$ rises with age at $+0.023\pm0.001$\,dex\,Gyr$^{-1}$, the usual disk behavior \citep{delgadog2019abundance,swastik2023age}. $[\mathrm{Th/Fe}]$ rises more slowly, at $+0.008$\,dex\,Gyr$^{-1}$, so that $[\mathrm{Th/Eu}]$ declines at $-0.014\pm0.002$\,dex\,Gyr$^{-1}$. This has the sign expected from radioactive decay and about two thirds of its rate. Because age is correlated with $T_{\rm eff}$ in this sample ($r=-0.30$) and the $[\mathrm{Eu/Fe}]$ of \citet{delgadoe2017chemical} varies with $T_{\rm eff}$ at fixed $[\mathrm{Fe/H}]$ ($-0.009\pm0.001$\,dex per 100\,K among non-hosts), we repeated the fit with $T_{\rm eff}$ as a covariate, which gives a $[\mathrm{Th/Eu}]$ slope of $-0.016\pm0.003$\,dex\,Gyr$^{-1}$, 74\% of the decay rate. The departure from the decay slope comes from the oldest stars. Stars younger than 9\,Gyr follow it closely, with median residuals of $+0.007\pm0.018$, $-0.016\pm0.012$, and $+0.008\pm0.015$\,dex at 0--3, 3--6, and 6--9\,Gyr, whereas stars older than 9\,Gyr lie above it by $+0.062\pm0.026$\,dex at 9--11\,Gyr and $+0.052\pm0.026$\,dex above 11\,Gyr. The age uncertainties of \citet{delgadog2019abundance} do not grow with age in this sample (median 0.85\,Gyr above 11\,Gyr), so the excess is not caused by larger age errors in old stars. It is present in both thin-disk (27 stars) and thick-disk or high-$\alpha$ (57 stars) members, and fitting only stars younger than 9\,Gyr gives $-0.020\pm0.003$\,dex\,Gyr$^{-1}$, 95\% of the decay rate. Higher $[\mathrm{Th/Eu}]$ in old stars has also been found in Kepler-field red giants \citep{azhari2025theu}.

The Eu abundances also separate the two parts of the host comparison, namely whether hosts differ in $r$-process material as a whole, and whether Th differs from the other $r$-process elements. With the baseline of Section~\ref{subsec:control} ($[\mathrm{Fe/H}]$ and $T_{\rm eff}$), the $[\mathrm{Eu/Fe}]$ of hosts equals that of non-hosts ($+0.012\pm0.009$\,dex, Mann--Whitney $p=0.52$; 111 hosts and 314 non-hosts), so planet hosts are not deficient in $r$-process material. Their $[\mathrm{Th/Eu}]$ is lower by $0.028\pm0.017$\,dex ($p=0.04$), the same as the deficit in their $[\mathrm{Th/Fe}]$ in the same stars ($0.029\pm0.014$\,dex, $p=0.03$), so the deficit is specific to Th. With age as a further covariate (108 hosts) the $[\mathrm{Th/Eu}]$ offset is $-0.019\pm0.013$\,dex ($p=0.14$), so the Eu subset alone does not establish it.

To test the Eu abundances of \citet{delgadoe2017chemical}, we compared them with two independent analyses. For the 60 quality-screened stars in common with \citet{battistini2016origin} the HARPS-GTO $[\mathrm{Eu/Fe}]$ is lower by a median 0.05\,dex with a robust scatter of 0.07\,dex, and for the 178 stars in common with the AMBRE catalog of \citet{guiglion2018ambre}, which used several Eu\,II lines in archival HARPS, FEROS, and UVES spectra, it is lower by 0.08\,dex with a scatter of 0.09\,dex. The scatter matches the quoted HARPS-GTO uncertainty, and the AMBRE offset is the same for hosts and non-hosts. With the AMBRE Eu, available for 273 quality-screened stars (64 hosts), the hosts' $[\mathrm{Eu/Fe}]$ again equals that of non-hosts ($+0.008\pm0.020$\,dex, $p=0.27$), their $[\mathrm{Th/Eu}]$ is lower by $0.036\pm0.023$\,dex ($p=0.03$), and $[\mathrm{Th/Eu}]$ declines with age at $-0.016\pm0.003$\,dex\,Gyr$^{-1}$, all consistent with the results from the HARPS-GTO Eu.

The decline in $[\mathrm{Th/Eu}]$ thus consists of radioactive decay plus a change in the Th/Eu production ratio over time, possibly a higher ratio in the early disk, but the two cannot be fully separated with these data.

\section{Discussion}\label{sec:Discussion}

\subsection{What the host comparison constrains}

The two mechanisms proposed for a host-specific Th offset are inheritance from a compositionally distinct natal cloud and sequestration of Th into planetary solids. Rare-event $r$-process enrichment produces substantial cloud-to-cloud scatter at fixed $[\mathrm{Fe/H}]$ \citep{2025A&A...694A.180M}, but the host offset we find is only 0.031\,dex (Section~\ref{subsec:control}), and the hosts' $[\mathrm{Eu/Fe}]$ equals that of non-hosts. Planet hosts therefore do not preferentially form in $r$-process-poor gas, and a natal-cloud origin of the Th offset would require a variation in the Th/Eu production ratio between clouds.

Sequestration does not naturally produce a $[\mathrm{Th/Fe}]$ offset, because Th is refractory and planetary solids remove it together with the rock-forming elements. Locking two to four Earth masses of bulk-Earth material into planets, of the order invoked for the solar refractory depletion \citep{melendez2009peculiar}, would lower both Th and Fe in the $\sim0.025\,M_\odot$ convective zone of a solar-type star by 0.03--0.06\,dex, but would leave $[\mathrm{Th/Fe}]$ essentially unchanged, since the Th/Fe ratio of the bulk Earth is close to solar \citep{huang2013reference,mcdonough2003compositional}. Only Fe-poor silicate material changes $[\mathrm{Th/Fe}]$. The same mass of bulk-silicate-Earth rock \citep{huang2013reference,2015ApJ...806..139U} would lower $[\mathrm{Th/Fe}]$ by 0.04--0.08\,dex, but would also lower $[\mathrm{Mg/Fe}]$ by 0.035--0.075\,dex and $[\mathrm{Si/Fe}]$ by 0.03--0.06\,dex, whereas at fixed $[\mathrm{Fe/H}]$ and $T_{\rm eff}$ the hosts have higher $[\mathrm{Mg/Fe}]$ and $[\mathrm{Si/Fe}]$ than the non-hosts (Section~\ref{subsec:control}). In both cases $[\mathrm{Th/Mg}]$ changes by less than 0.01\,dex. Sequestration of Earth-like rock therefore cannot account for the host offset.

If the offset is astrophysical, it requires the natal clouds of planet hosts to have had a slightly lower Th/Eu production ratio than those of non-hosts. Rocky planets around these hosts would then contain about 7\% less Th, and correspondingly less radiogenic heat from Th, than planets around non-hosts of the same metallicity, a difference much smaller than the star-to-star range among solar twins \citep{2015ApJ...806..139U}.

\subsection{$[\mathrm{Th/Eu}]$ and cosmochronometry}

The decline of $[\mathrm{Th/Eu}]$ with age has the sign expected from $^{232}$Th decay and 66--74\% of its rate, depending on whether $T_{\rm eff}$ is controlled. Read at face value, it is consistent with Th and Eu having been produced in a broadly similar ratio throughout the history of the local disk, with decay accounting for most of the age trend. The robust scatter in $[\mathrm{Th/Eu}]$ at fixed age, $\approx0.10$\,dex, corresponds to $\approx5$\,Gyr in a single-star decay age, so Th-to-Eu ages for individual disk dwarfs remain impractical at this precision, while the ensemble trend is measurable. Separating decay from a time-variable production ratio would require an independent constraint on the latter, for example from $[\mathrm{U/Th}]$ in stars where U is measurable, and a homogeneous re-analysis of Eu with the same pipeline and error treatment as Th.

\subsection{Caveats}\label{subsec:caveats}

The analysis is carried out in 1D LTE. No NLTE calculations exist for Th\,II, but because singly ionized Th is the dominant species, the corrections should be modest ($\lesssim0.1$\,dex for comparable species; \citealt{2017A&A...605A..53M,bergemann2012nlte}), and 3D effects can shift the absolute solar Th abundance by $\sim0.1$\,dex \citep{2008A&A...488.1031C}. The differential host comparison cancels most of these terms, but at fixed $[\mathrm{Fe/H}]$ the $[\mathrm{Th/Fe}]$ of non-hosts rises with $T_{\rm eff}$ by 0.014\,dex per 100\,K, also when age is included. Since the Th abundance of a dwarf should not depend on its temperature at fixed composition and age, this is a modeling systematic, possibly from NLTE or 3D effects in Th\,II or Fe\,I, which is why we include $T_{\rm eff}$ explicitly in the controlled analyses. It is unlikely to come from the Co\,I blend, because removing it would require a Co\,I $\log gf$ 0.28\,dex below the laboratory value, seven times the laboratory uncertainty.

The Co\,I 4019.13\,\AA\ hyperfine group and V\,I 4019.134\,\AA\ coincide with Th\,II, so the solar calibration constrains only their combined strength, given the adopted solar Th abundance. Since Co\,I and V\,I are neutral and Th\,II is ionized, an error in how that absorption is shared would grow with distance from solar $T_{\rm eff}$ and with $[\mathrm{Co/Fe}]$. Its effect is quantified in Section~\ref{subsec:solar}, and 3D NLTE modeling of the solar feature would show whether the 0.13\,dex adjustment to the Co\,I $\log gf$ is needed. Convective line asymmetries are not modeled. The 1D profile of Fe\,I 4019.042\,\AA\ is symmetric, whereas real profiles are asymmetric, and the red wing of this line overlaps Th\,II. The fitted radial velocity absorbs the mean convective shift of the blend, and the window term includes a fit that excludes the Fe\,I core. Masking the red wing of Fe\,I changes the host offset from $-0.031$ to $-0.018$\,dex, but a full 3D analysis of the sample remains to be done.

The Mg, Si, Cr, and Eu abundances, the ages, and the planet masses come from external catalogs and were not re-derived here. The ages have a median uncertainty of 1.7\,Gyr, which flattens fitted age slopes, so the true $[\mathrm{Th/Eu}]$ decline may be closer to the decay rate. Finally, some non-hosts may host planets below current detection limits, which would dilute any real host signal.

\section{Summary and Conclusions}\label{sec:Conclu}

We have measured Th from the Th\,II 4019.129\,\AA\ line in 823 FGK dwarfs from HARPS-GTO (154 hosts, 669 non-hosts), with the blending lines calibrated on the Sun and a four-component error budget for every star. The median uncertainty is 0.18\,dex, dominated by the choice of fit window and conservative compared with the observed scatter of 0.09\,dex. Missing molecular lines, including CN, are negligible. Our main results are the following.

\begin{enumerate}
    \item In the 624-star quality-screened sample and with the solar calibration, $[\mathrm{Th/Fe}]$ declines with $[\mathrm{Fe/H}]$ at $-0.22\pm0.02$, similar to $[\mathrm{Mg/Fe}]$, and $[\mathrm{Th/Mg}]$ is flat, so Th in the disk evolves like an $\alpha$ element.
    \item Planet hosts are Th-poor. At fixed $[\mathrm{Fe/H}]$ and $T_{\rm eff}$ their $[\mathrm{Th/Fe}]$ is lower than that of non-hosts by $0.031\pm0.014$\,dex, or $0.057\pm0.016$\,dex with the laboratory Co\,I $\log gf$, and the offset is negative in every line-list test. Their $[\mathrm{Eu/Fe}]$ equals that of non-hosts, also with the independent AMBRE Eu abundances, so the deficit is specific to Th, and the larger $[\mathrm{Th/Mg}]$ and $[\mathrm{Th/Si}]$ deficits reflect the Mg and Si enhancement of hosts. The offset is absent in the 5600--6000\,K stars and strongest above 6000\,K, so a temperature-dependent systematic cannot be excluded.
    \item No significant difference is found between low-mass-planet and giant-planet hosts, although with only 44 low-mass-planet hosts differences below about 0.1\,dex cannot be excluded.
    \item $[\mathrm{Th/Eu}]$ declines with age at $-0.014\pm0.002$\,dex\,Gyr$^{-1}$, or $-0.016\pm0.003$\,dex\,Gyr$^{-1}$ at fixed $T_{\rm eff}$, with the sign of $^{232}$Th decay and 66--74\% of its rate. The star-to-star scatter ($\approx0.1$\,dex, or $\approx5$\,Gyr) still rules out Th-to-Eu ages for individual dwarfs.
\end{enumerate}

Sequestration of rock into planets cannot produce the offset without lowering $[\mathrm{Mg/Fe}]$, so an astrophysical origin would point to a slightly lower Th/Eu production ratio in the natal clouds of planet hosts, and to about 7\% less Th in their rocky planets. Confirming the offset will require an independent check of the Co\,I $\log gf$, solar-twin samples, higher S/N in the 4019\,\AA\ region, and 3D NLTE modeling of the Th\,II line.

\begin{acknowledgments}
This work made use of the NASA Exoplanet Archive, which is operated by the California Institute of Technology under contract with the National Aeronautics and Space Administration under the Exoplanet Exploration Program. We acknowledge the CINECA award under the ISCRA initiative (project IscrC\_PRODISK) for the availability of high-performance computing resources and support on the Leonardo supercomputer. We are thankful to the Inter-University Centre for Astronomy and Astrophysics (IUCAA), Pune, India, for access to research resources under the IUCAA Visiting Associateship Programme, and to the Indian Space Research Organisation (ISRO), Department of Space, Government of India, for support through the RESPOND project (No. ISRO/RES/3/1034/24-25). The work at PRL is supported by the Department of Space. This research was supported in part by the International Centre for Theoretical Sciences (ICTS) for participating in the program ``Exploring Exoplanets: The Journey to Discover New Frontiers and Habitable Worlds 2026'' (code: ICTS/EXOPLANETS2026/03). S.C.\ is funded by the European Union (ERC, UNVEIL, 101076613). Views and opinions expressed are those of the authors only and do not necessarily reflect those of the European Union or the European Research Council; neither the European Union nor the granting authority can be held responsible for them. S.C.\ acknowledges financial contribution from PRIN-MUR 2022YP5ACE.
\end{acknowledgments}

\software{Numpy \citep{2020Natur.585..357H}, Topcat \citep{2005ASPC..347...29T}, Astropy \citep{astropy:2013}, Scikit-learn \citep{scikit-learn}, Matplotlib \citep{4160265}, Scipy \citep{2020NatMe..17..261V}, TSFitPy \citep{2023A&A...669A..43G,2023MNRAS.525.3718S}, Turbospectrum \citep{1998A&A...330.1109A,2012ascl.soft05004P}, RASSINE \citep{2020A&A...640A..42C}.}

\appendix

\section{Line list}\label{linelist}

Table~\ref{tab:linelist} lists the atomic lines in the synthesis window with the $\log gf$ values used in the fits, that is, after the solar calibration of Section~\ref{subsec:solarcal}. Hyperfine-structure groups of Co\,I are listed by their $gf$-weighted wavelength and total $\log gf$, with the number of components in parentheses; the components are given in the line-list file that accompanies this article. The $^{12}$CH and $^{13}$CH lines of \citet{masseron2014ch} are not listed.

\startlongtable
\begin{deluxetable}{lccc}
\tablecaption{Atomic lines used in the synthesis of the Th\,II 4019.129\,\AA\ region.\label{tab:linelist}}
\tablehead{
\colhead{Species} & \colhead{Wavelength (\AA)} & \colhead{LEP (eV)} & \colhead{$\log gf$}
}
\startdata
Nd II         & 4018.820 & 0.064 & $-0.890$ \\
Cr I          & 4018.826 & 3.648 & $-2.629$ \\
Cr I          & 4018.863 & 4.440 & $-2.822$ \\
Fe I          & 4018.887 & 4.256 & $-2.350$ \\
Ce II         & 4018.900 & 1.013 & $-1.220$ \\
V I           & 4018.929 & 2.581 & $-0.554$ \\
Pr II         & 4018.963 & 0.205 & $-0.349$ \\
Mn I          & 4018.987 & 4.354 & $-1.883$ \\
Fe I          & 4019.002 & 4.320 & $-3.799$ \\
Fe I          & 4019.042 & 2.608 & $-2.908$ \\
V II          & 4019.044 & 3.753 & $-1.231$ \\
Ce II         & 4019.057 & 1.014 & $-0.497$ \\
Mn I          & 4019.066 & 4.666 & $-0.633$ \\
Ni I          & 4019.067 & 1.935 & $-3.483$ \\
Fe II         & 4019.110 & 9.825 & $-3.102$ \\
Co I (HFS, 9) & 4019.126 & 2.280 & $-2.404$ \\
Co I          & 4019.129 & 2.871 & $-5.163$ \\
Th II         & 4019.129 & 0.000 & $-0.228$ \\
V I           & 4019.134 & 1.804 & $-2.134$ \\
Co I          & 4019.143 & 2.871 & $-5.142$ \\
Fe II         & 4019.181 & 7.653 & $-3.532$ \\
Co I          & 4019.210 & 2.871 & $-4.821$ \\
Cr II         & 4019.289 & 5.330 & $-5.604$ \\
Co I (HFS, 12) & 4019.289 & 0.582 & $-3.222$ \\
Co I (HFS, 12) & 4019.299 & 0.629 & $-3.759$ \\
\enddata
\end{deluxetable}

\bibliography{Bibliography}
\bibliographystyle{aasjournalv7}
\end{document}